\documentclass[conference]{IEEEtran}
\IEEEoverridecommandlockouts

\usepackage{amsmath,amssymb,amsfonts}
\usepackage{algorithmic}
\usepackage{graphicx}
\usepackage{textcomp}
\usepackage[dvipsnames,svgnames,table]{xcolor}
\def\BibTeX{{\rm B\kern-.05em{\sc i\kern-.025em b}\kern-.08em
    T\kern-.1667em\lower.7ex\hbox{E}\kern-.125emX}}
\usepackage{siunitx}
\usepackage{booktabs}
\usepackage{enumitem}

\usepackage{tikz}
\usetikzlibrary{patterns}
\usetikzlibrary{shapes,arrows}
\usetikzlibrary{shapes.multipart}
\usetikzlibrary{arrows.meta}
\usetikzlibrary{circuits.ee.IEC}
\usetikzlibrary{backgrounds}
\usetikzlibrary{calc}
\usepackage[americaninductors]{circuitikz}
\usetikzlibrary{positioning}
\usepackage{pgfplots}
\pgfplotsset{compat=1.18}
\usepgfplotslibrary{groupplots, dateplot}
\pgfplotsset{compat=newest}
\usepackage{wasysym}

\usepackage{tabularx}  %
\usepackage{booktabs}

\usepackage{subcaption}
\usepackage{eso-pic}
\AddToShipoutPictureFG*{\AtPageUpperLeft{\raisebox{-1.1cm}{%
  \makebox[\paperwidth]{\parbox{0.85\paperwidth}{\centering\footnotesize
  This work has been submitted to the IEEE for possible publication. Copyright may be transferred without notice, after which this version may no longer be accessible.}}}}}

\usepackage[backend=biber,style=ieee,dashed=false, doi=false, url=false, mincitenames=1, minbibnames=1, maxbibnames=1, maxnames=1]{biblatex}
\AtBeginBibliography{\footnotesize}

\AtEveryBibitem{%
  \clearfield{issn}
  \clearfield{isbn}
  \ifboolexpr{%
    test {\ifentrytype{article}}
    or
    test {\ifentrytype{book}}%
  }{%
    \clearfield{url}%
  }{}%
}

\usepackage[acronym]{glossaries}

\newacronym{2d}{2D}{two-dimensional}
\newacronym{3d}{3D}{three-dimensional}
\newacronym{3gpp}{3GPP}{3rd generation partnership project}
\newacronym{4g}{4G}{fourth-generation}
\newacronym{5g}{5G}{fifth-generation}
\newacronym{6dof}{6DoF}{six degrees of freedom}
\newacronym{6g}{6G}{sixth-generation}
\newacronym{abp}{ABP}{authentication by personalisation}
\newacronym{ac}{AC}{alternating current}
\newacronym{aclr}{ACLR}{adjacent channel leakage ratio}
\newacronym{adc}{ADC}{analog-to-digital converter}
\newacronym{adr}{ADR}{adaptive data rate}
\newacronym{aes}{AES}{Advanced Encryption Standard}
\newacronym{afe}{AFE}{analog front end}
\newacronym{ag}{AG}{array gain}
\newacronym{agc}{AGC}{automatic gain controller}
\newacronym{agps}{A-GPS}{Assisted Global Positioning System} %
\newacronym{ai}{AI}{artificial intelligence}
\newacronym{alk}{ALK}{Alkaline}
\newacronym{am}{AM}{amplitude modulation}
\newacronym{amam}{AM/AM}{amplitude modulation to amplitude modulation}
\newacronym{amc}{AMC}{automatic modulation classification}
\newacronym{amp}{AMP}{approximate message passing}
\newacronym{ampm}{AM/PM}{amplitude modulation to phase modulation}
\newacronym{aoa}{AOA}{angle-of-arrival}
\newacronym{aod}{AOD}{angle-of-departure}
\newacronym{ap}{AP}{access point}
\newacronym{api}{API}{application program interface}
\newacronym{apt}{APT}{acoustic power transfer}
\newacronym{apu}{APU}{access point unit}
\newacronym{ar}{AR}{augmented reality}
\newacronym{arima}{ARIMA}{Auto-Regressive Integrated Moving Average}
\newacronym{arp}{ARP}{Antenna Reference Point}
\newacronym{asic}{ASIC}{application specific integrated circuit}
\newacronym{ask}{ASK}{amplitude-shift keying}
\newacronym{at}{AT}{ATtention}
\newacronym{auv}{AUV}{autonomous underwater vehicle}
\newacronym{awg}{AWG}{arbitrary waveform generator}
\newacronym{awgn}{AWGN}{additive white Gaussian noise}
\newacronym{baw}{BAW}{bulk acoustic wave}
\newacronym{bb}{BB}{base-band}
\newacronym{bc}{BC}{backscatter communication}
\newacronym{bd}{BD}{backscatter device}
\newacronym{be}{BE}{Belgium}
\newacronym{ber}{BER}{bit error rate}
\newacronym{bf}{BF}{beamforming}
\newacronym{bga}{BGA}{ball grid array}
\newacronym{bldc}{BLDC}{brushless DC}
\newacronym{ble}{BLE}{Bluetooth Low Energy}
\newacronym{bod}{BOD}{Brown-Out Detection}
\newacronym{bom}{BOM}{bill of materials}
\newacronym{bpsk}{BPSK}{binary phase-shift keying}
\newacronym{brp}{BRP}{beam refinement process}
\newacronym{bs}{BS}{base station}
\newacronym{bu}{BU}{booster unit}
\newacronym{bw}{BW}{bandwidth}
\newacronym{ca}{CA}{carrier emitter}
\newacronym{cad}{CAD}{channel activity detection}
\newacronym{cars}{CARS}{calibration reference signal}
\newacronym{cbm}{CBM}{condition based maintenance}
\newacronym{cc}{CC}{constant current}
\newacronym{cca}{CCA}{clear channel assessment}
\newacronym{ccdf}{CCDF}{complementary cumulative distribution function}
\newacronym{cnn}{CNN}{convolutional neural network}
\newacronym{ccnn}{CCNN}{circular convolutional neural network}
\newacronym{ccs}{CCS}{correlative channel sounder}
\newacronym{cdf}{CDF}{cumulative distribution function}
\newacronym{cdma}{CDMA}{code division-multiple access}
\newacronym{cdrx}{CDRX}{connected mode DRX}
\newacronym{ce}{CE}{coverage enhancement}
\newacronym{ced}{CED}{cumulative energy density}
\newacronym{cf}{CF}{cell-free}
\newacronym{cfmmimo}{CF-mMIMO}{cell-free massive MIMO}
\newacronym{cfo}{CFO}{carrier frequency offset}
\newacronym{cir}{CIR}{channel impulse response}
\newacronym{cla}{CLA}{closed-loop approach}
\newacronym{clk}{CLK}{clock}
\newacronym{cmos}{CMOS}{complementary metal oxide semiconductor}
\newacronym{cordic}{CORDIC}{coordinate rotation digital computer}
\newacronym{cost}{COST}{commercial off-the-shelf}
\newacronym{cots}{COTS}{commercial off-the-shelf}
\newacronym{cp}{CP}{cyclic prefix}
\newacronym{cpt}{CPT}{capacitive power transfer}
\newacronym{cpu}{CPU}{central-processing unit}
\newacronym{cpw}{CPW}{coplanar waveguide}
\newacronym{cqi}{CQI}{channel quality indicator}
\newacronym{cr}{CR}{coding rate}
\newacronym{crc}{CRC}{cyclic redundancy check}
\newacronym{crlb}{CRLB}{Cram\'er-Rao lower bound}
\newacronym{crs}{CRS}{cell reference signal}
\newacronym{cs}{CS}{compressed sensing}
\newacronym{cse}{CSE}{channel state estimation}
\newacronym{csi}{CSI}{channel state information}
\newacronym{csp}{CSP}{contact service point}
\newacronym{css}{CSS}{chirp spread spectrum}
\newacronym{cu}{CU}{central unit}
\newacronym{cv}{CV}{constant voltage}
\newacronym{cw}{CW}{continuous wave}
\newacronym{d2d}{D2D}{device-to-device}
\newacronym{dab}{DAB}{Digital Audio Broadcasting}
\newacronym{dac}{DAC}{digital-to-analog converter}
\newacronym{dan}{DAN}{Drone Area Network}
\newacronym{daq}{DAQ}{data acquisition system}
\newacronym{das}{DAS}{distributed antenna systems}
\newacronym{dbpsk}{DBPSK}{Differential Binary Phase Shift Keying}
\newacronym{dc}{DC}{direct current}
\newacronym{dcc}{DCC}{dynamic cooperation clustering}
\newacronym{ddc}{DDC}{digital down conversion}
\newacronym{de}{DE}{drain efficiency}
\newacronym{dft}{DFT}{discrete Fourier transform}
\newacronym{dl}{DL}{downlink}
\newacronym{dlc}{DLC}{Distributed Laser Charging}
\newacronym{dli}{DLI}{direct link interference}
\newacronym{dlt}{DLT}{Distributed Ledger Technology}
\newacronym{dm}{DM}{diffuse multipath}
\newacronym{dma}{DMA}{Direct Memory Access}
\newacronym{dmac}{DMAC}{Direct Memory Access Controller}
\newacronym{dmc}{DMC}{diffuse multipath component}
\newacronym{dmimo}{D-MIMO}{distributed MIMO}
\newacronym{dnn}{DNN}{deep neural network}
\newacronym{doa}{DOA}{direction-of-arrival}
\newacronym{dp}{DP}{differencial privacy}
\newacronym{dpd}{DPD}{digital pre-distortion}
\newacronym{dpdk}{DPDK}{Data Plane Development Kit}
\newacronym{dram}{DRAM}{dynamic random-access memory}
\newacronym{drcs}{$\Delta$RCS}{differential-radar cross section}
\newacronym{drx}{DRX}{Discontinuous Reception Mode}
\newacronym{dscnn}{DS-CNN}{Depthwise‑Separable Convolutional Neural Network}
\newacronym{dsb}{DSB}{double-sideband}
\newacronym{dsl}{DSL}{digital subscriber line}
\newacronym{dsp}{DSP}{digital signal processing}
\newacronym{dss}{DSS}{Dataset Storage Standard}
\newacronym{duc}{DUC}{digital up-converter}
\newacronym{dvb}{DVB}{Digital Video Broadcasting}
\newacronym{e2e}{E2E}{end-to-end}
\newacronym{easa}{EASA}{European Union Aviation Safety Agency}
\newacronym{ebg}{EBG}{electromagnetic bandgap}
\newacronym{ec}{EC}{European Commission}
\newacronym{ecc}{ECC}{elliptic curve cryptography}
\newacronym{ecdf}{eCDF}{empirical cumulative distribution function}
\newacronym{ecdlp}{ECDLP}{elliptic curve discrete logarithm problem}
\newacronym{ecsp}{ECSP}{edge computing service point}
\newacronym{edlc}{EDLC}{electrostatic double-layer capacitors}
\newacronym{edrx}{eDRX}{Extended Discontinuous Reception Mode}
\newacronym{ee}{EE}{energy efficiency}
\newacronym{egprs}{EGPRS}{Enhanced Data Rates for GSM Evolution}
\newacronym{eh}{EH}{energy harvesting}
\newacronym{eirp}{EIRP}{equivalent isotropically radiated power}
\newacronym{em}{EM}{electromagnetic}
\newacronym{embb}{eMBB}{enhanced Mobile Broadband}
\newacronym{en}{EN}{energy neutral}
\newacronym{end}{END}{energy-neutral device}
\newacronym{enob}{ENOB}{effective number of bits}
\newacronym{eol}{EoL}{end of life}
\newacronym{ep}{EP}{energy profiler}
\newacronym{epu}{EPU}{edge processing unit}
\newacronym{er}{ER}{Energy Receiver}
\newacronym{erp}{ERP}{effective radiation power}
\newacronym[plural=ESCs,firstplural=electronic speed controllers (ESCs)]{esc}{ESC}{electronic speed control}
\newacronym{esd}{ESD}{electrostatic discharge}
\newacronym{esl}{ESL}{electronic shelf label}
\newacronym{esr}{ESR}{equivalent series resistance}
\newacronym{et}{ET}{Energy Transmitter}
\newacronym{etsi}{ETSI}{European Telecommunications Standards Institute}
\newacronym{eu}{EU}{European Union}
\newacronym{evd}{EVD}{eigenvalue decomposition}
\newacronym{evm}{EVM}{Error Vector Magnitude}
\newacronym{ewlb}{eWLB}{Embedded Wafer Level Ball Grid Array}
\newacronym{fa}{FA}{federation anchor}
\newacronym{fair}{FAIR}{Findability, Accessibility, Interoperability, and Reuse of digital assets}
\newacronym{fd}{FD}{front-haul distance}
\newacronym{fdev}{$\Delta$f}{frequency deviation}
\newacronym{fdd}{FDD}{frequency-division duplexing}
\newacronym{fde}{FDE}{frequency domain equalizer}
\newacronym{fdm}{FDM}{frequency-division multiplexing}
\newacronym{fdma}{FDMA}{frequency division multiple access}
\newacronym{fem}{FEM}{finite element analysis}
\newacronym{fet}{FET}{field effect transistor}
\newacronym{fembb}{feMBB}{further enhanced mobile broadband}
\newacronym{fft}{FFT}{fast Fourier transform}
\newacronym{fh}{FH}{fronthaul}
\newacronym{fhss}{FHSS}{frequency hopping spread spectrum}
\newacronym{fifo}{FIFO}{First In, First Out}
\newacronym{fim}{FIM}{Fisher information matrix}
\newacronym{fits}{FITS}{Flexible Image Transport System}
\newacronym{fl}{FL}{federated learning}
\newacronym{flrc}{FLRC}{Fast Long Range Communication}
\newacronym{fom}{FoM}{figure of merit}
\newacronym{fov}{FOV}{field of view}
\newacronym{fpga}{FPGA}{field-programmable gate array}
\newacronym{fram}{FRAM}{Ferroelectric Random Access Memory}
\newacronym{fsk}{FSK}{frequency shift keying}
\newacronym{fspl}{FSPL}{free space path loss}
\newacronym{fss}{FSS}{frequency selective surface}
\newacronym{gan}{GaN}{Gallium Nitride}
\newacronym{gb}{GB}{grant-based}
\newacronym{gdpr}{GDPR}{general data protection regulation}
\newacronym{gf}{GF}{grant-free}
\newacronym{gfsk}{GFSK}{Gaussian frequency-shift keying}
\newacronym{gmsk}{GMSK}{Gaussian minimum-shift keying}
\newacronym{gnb}{gNB}{Next Generation Node B}
\newacronym{gni}{GNI}{gross national income}
\newacronym{gnn}{GNN}{graph neural network}
\newacronym{gnss}{GNSS}{global navigation satellite system}
\newacronym{gpclk}{GPCLK}{general purpose clock}
\newacronym{gpio}{GPIO}{General-Purpose Input/Output}
\newacronym{gpl}{GPL}{GNU General Public License}
\newacronym{gprs}{GPRS}{General Packet Radio Services}
\newacronym{gps}{GPS}{Global Positioning System}
\newacronym{gpu}{GPU}{graphical processing unit}
\newacronym{grc}{GRC}{GNU Radio Companion}
\newacronym{gscm}{GSCM}{geometry‐based stochastic model}
\newacronym{gsm}{GSM}{Global System for Mobile Communications}  %
\newacronym{gwp}{GWP}{Global Warming Potential}
\newacronym{harq}{HARQ}{hybrid automatic repeat request}
\newacronym{hat}{HAT}{hardware attached on top}
\newacronym{hcs}{HCS}{human-centric services}
\newacronym{hdf5}{HDF5}{Hierarchical Data Format version 5}
\newacronym{hfss}{HFSS}{High Frequency Simulator Software}
\newacronym{hmd}{HMD}{head-mounted display}
\newacronym{hpbm}{HPBM}{half power beam width}
\newacronym{hlc}{HLC}{Hybrid Layer Capacitor}
\newacronym{HyMPRo}{HyMPRo}{Hybrid Multi-Path Routing algorithm}
\newacronym{i.i.d.}{i.i.d.}{independent and identically distributed}
\newacronym{i2c}{I2C}{Inter-Integrated Circuit}
\newacronym{i2s}{I2S}{Inter-IC Sound}
\newacronym{iaq}{IAQ}{Indoor Air Quality}
\newacronym{ib}{IB}{in-band}
\newacronym{ibbc}{IBBC}{inter-band beam configuration}
\newacronym{ibo}{IBO}{input back-off}
\newacronym{ic}{IC}{integrated circuit}
\newacronym{iccs}{ICCS}{Ilmsens correlative channel sounder}
\newacronym{ici}{ICI}{intercarrier interference}
\newacronym{icnirp}{ICNIRP}{International Commission on Non-Ionizing Radiation Protection}
\newacronym{id}{ID}{information decoding}
\newacronym{idft}{IDFT}{inverse discrete Fourier transform}
\newacronym{if}{IF}{intermediate-frequency}
\newacronym{iid}{i.i.d.}{independently and identically distributed}
\newacronym{iis}{IIS}{integrated information system}
\newacronym{im}{IM}{intermodulation}
\newacronym{imd}{IMD}{intermodulation distortion}
\newacronym{imu}{IMU}{inertial measurement unit}
\newacronym{inh}{InH}{indoor hotspot office}
\newacronym{int8}{INT8}{8-bit Integer}
\newacronym{io}{IO}{input/output}
\newacronym{ioe}{IoE}{Internet of Everything}
\newacronym{iot}{IoT}{Internet of Things}
\newacronym{ipt}{IPT}{inductive power transfer}
\newacronym{ipy}{IPY}{Interventions per Year}
\newacronym{iq}{IQ}{in-phase and quadrature}
\newacronym{iqi}{IQI}{IQ imbalance}
\newacronym{ir}{IR}{infrared}
\newacronym{isi}{ISI}{intersymbol interference}
\newacronym{ism}{ISM}{industrial, scientific and medical}
\newacronym{isp}{ISP}{internet service provider}
\newacronym{itu}{ITU}{International Telecommunication Union}
\newacronym{jesd}{JESD}{Joint Electron Devices Engineering Council}
\newacronym{jfet}{JFET}{junction field effect transistor}
\newacronym{kpi}{KPI}{key performance indicator}
\newacronym{kvi}{KVI}{key value indicator}
\newacronym{larva}{LARVA}{LARge Virtual Array}
\newacronym{lca}{LCA}{life cycle assessment}
\newacronym{lco}{LCO}{lithium cobalt oxide}
\newacronym{ldo}{LDO}{Low-dropout voltage regulator}
\newacronym{ldpc}{LDPC}{low-density parity-check}
\newacronym{led}{LED}{Light Emitting Diode}
\newacronym{less}{LESS}{Low Energy Scheduler Solution}
\newacronym{lfp}{LFP}{lithium iron phosphate}
\newacronym{lib}{LIB}{Lithium-Ion Battery}
\newacronym{lic}{LIC}{lithium-ion capacitor}
\newacronym{lid}{LID}{Lithium Iron Disulfide}
\newacronym{lidar}{LiDAR}{light detection and ranging}
\newacronym{liion}{Li-ion}{lithium-ion}
\newacronym{lipo}{LiPo}{lithium polymer}
\newacronym{lis}{LIS}{large intelligent surface}
\newacronym{llh}{LLH}{log-likelihood}
\newacronym{lmd}{LMD}{Lithium Manganese Dioxide}
\newacronym{lmmse}{LMMSE}{least minimum mean square error}
\newacronym{lmo}{LMO}{lithium ion manganese oxide}
\newacronym{lna}{LNA}{low-noise amplifier}
\newacronym{lo}{LO}{local oscillator}
\newacronym{lora}{LoRa}{long range}
\newacronym{lorawan}{LoRaWAN}{long-range wide-area network}
\newacronym{los}{LoS}{line-of-sight}
\newacronym{lp}{LP}{linear programming}
\newacronym{lpf}{LPF}{low-pass filter}
\newacronym{lpt}{LPT}{laser power transfer}
\newacronym{lpwa}{LPWA}{Low Power Wide Area}
\newacronym{lpwan}{LPWAN}{low-power wide-area network}
\newacronym{lpwans}{LPWANs}{Low-Power Wide-Area Networks}
\newacronym{lqi}{LQI}{link quality indicator}
\newacronym{lrelu}{LReLU}{leaky rectified linear unit}
\newacronym{lrt}{LRT}{likelihood-ratio test}
\newacronym{ls}{LS}{least squares}
\newacronym{lsa}{LSA}{large synthetic array}
\newacronym{lsf}{LSF}{large-scale fading}
\newacronym{lsfc}{LSFC}{large-scale fading component}
\newacronym{lstm}{LSTM}{Long Short-Term Memory}
\newacronym{ltc}{LTC}{lithium thionyl chloride}
\newacronym{lte}{LTE}{Long Term Evolution}
\newacronym{lti}{LTI}{linear time-invariant}
\newacronym{lto}{LTO}{lithium titanate}
\newacronym{lusta}{LUSTA 5G }{Logistique mUltimodale Sécuritaire Téléopérée \& Autonome 5G}
\newacronym{m2m}{M2M}{machine to machine}
\newacronym{mac}{MAC}{Medium Access Control}
\newacronym{mate}{MATE}{millimeter-wave MIMO testbed}
\newacronym{mc}{MC}{Monte Carlo}
\newacronym{mcl}{MCL}{Maximum Coupling Loss}
\newacronym{mcs}{MCS}{modulation and coding scheme}
\newacronym{mcu}{MCU}{microcontroller unit}
\newacronym{mec}{MEC}{multi-access edge computing}
\newacronym{mems}{MEMS}{micro-electromechanical systems}
\newacronym{mf}{MF}{matched filter}
\newacronym{mfcc}{MFCC}{mel-frequency cepstral coefficients}
\newacronym{mimo}{MIMO}{multiple-input multiple-output}
\newacronym{miso}{MISO}{multiple-input single-output}
\newacronym{ml}{ML}{machine learning}
\newacronym{mlp}{MLP}{multilayer perceptron}
\newacronym{mmic}{MMIC}{monolithic microwave integrated circuit}
\newacronym{mmimo}{mMIMO}{massive MIMO}
\newacronym{mmse}{MMSE}{minimum mean square error}
\newacronym{mmtc}{mMTC}{massive machine-typed communication}
\newacronym{mmwave}{mmWave}{millimeter wave}
\newacronym{mn}{MN}{matching network}
\newacronym{mosfet}{MOSFET}{metal-oxide semiconductor field effect transistor}
\newacronym{mpc}{MPC}{multipath component}
\newacronym{mppt}{MPPT}{maximum power point tracking}
\newacronym{mr}{MR}{maximum ratio}
\newacronym{mrc}{MRC}{maximum ratio combining}
\newacronym{mrc_em}{MRC}{maximum ratio combining}
\newacronym{mrc_EM}{MRC}{Magnetic Resonance Coupling}
\newacronym{mrt}{MRT}{maximum ratio transmission}
\newacronym{mse}{MSE}{mean square error}
\newacronym{msk}{MSK}{Minimum-Shift Keying}
\newacronym{mtc}{MTC}{Machine-Type Communication}
\newacronym{multi-rat}{Multi-RAT}{multiple radio access technology}
\newacronym{multirat}{Multi-RAT}{Multiple Radio Access Technology}
\newacronym{music}{MUSIC}{MUltiple SIgnal Classification}
\newacronym{navauwall}{NAVAUWALL}{AUtomated NAVigation in WALLonia}
\newacronym{nb}{NB}{narrowband}
\newacronym{nbiot}{NB-IoT}{narrowband IoT}
\newacronym{nca}{NCA}{nickel cobalt aluminum}
\newacronym{netcdf}{NetCDF}{Network Common Data Form}
\newacronym{nf}{NF}{noise figure}
\newacronym{nfc}{NFC}{near-field communication}
\newacronym{nfv}{NFV}{network function virtualization}
\newacronym{ngmn}{NGMN}{Next Generation Mobile Networks }
\newacronym{ni}{NI}{National Instruments}
\newacronym{nicd}{NiCd}{nikkel cadmium}
\newacronym{nimh}{NiMH}{nikkel metal hydride}
\newacronym{nlos}{NLoS}{non-line-of-sight}
\newacronym{nmc}{NMC}{nickel manganese cobalt}
\newacronym{nmos}{nMOS}{n-channel metal-oxide semiconductor}
\newacronym{nn}{NN}{neural network}
\newacronym{nnls}{NNLS}{non-negative least squares}
\newacronym{noma}{NOMA}{non-orthogonal multiple access}
\newacronym{np}{NP}{Neyman-Pearson}
\newacronym{npbch}{NPBCH}{Narrowband Physical Broadcast Channel}
\newacronym{npss}{NPSS}{Narrow Band Primay Synchronization Signal}
\newacronym{nr}{NR}{New Radio}
\newacronym{nrs}{NRS}{Narrow Band Reference Signal}
\newacronym{nsss}{NSSS}{Narrowband Secondary Synchronization Signal}
\newacronym{ntp}{NTP}{network time protocol}
\newacronym{oai}{OAI}{OpenAirInterface} %
\newacronym{obw}{OBW}{occupied bandwidth}
\newacronym{ofdm}{OFDM}{orthogonal frequency-division multiplexing}
\newacronym{ofdma}{OFDMA}{orthogonal frequency-division multiple access}
\newacronym{ofdmim}{OFDM-IM}{OFDM with index modulation}
\newacronym{olos}{OLoS}{obstructed-line-of-sight}
\newacronym{oma}{OMA}{orthogonal multiple access}
\newacronym{oob}{OOB}{out-of-band}
\newacronym{ook}{OOK}{on-off keying}
\newacronym{oran}{O-RAN}{open radio-access network}
\newacronym{os}{OS}{operating system}
\newacronym{ota}{OTA}{over-the-air}
\newacronym{otaa}{OTAA}{over-the-air authentication}
\newacronym{p1}{P1}{Phase 1}
\newacronym{p2}{P2}{Phase 2}
\newacronym{p2p}{P2P}{point-to-point}
\newacronym{pa}{PA}{power amplifier}
\newacronym{pam}{PAM}{Passive acoustic monitoring}
\newacronym{pae}{PAE}{power-added efficiency}
\newacronym{pana}{PanA}{Panel A}
\newacronym{panb}{PanB}{Panel B}
\newacronym{papr}{PAPR}{peak-to-average power ratio}
\newacronym{pc}{PC}{pilot count}
\newacronym{pcb}{PCB}{printed circuit board}
\newacronym{pcen}{PCEN}{Per-Channel Energy Normalization}
\newacronym{pcg}{PCG}{power consumption gain}
\newacronym{pcie}{PCIe}{Peripheral Component Interconnect Express}
\newacronym{pcsi}{PCSI}{perfect channel state information}
\newacronym{pd}{PD}{powered device}
\newacronym{pdcch}{PDCCH}{physical downlink control channel}
\newacronym{pdf}{PDF}{probability density function}
\newacronym{pdp}{PDP}{power delay profile}
\newacronym{pdsch}{PDSCH}{physical downlink shared channel}
\newacronym{pe}{PE}{processing element}
\newacronym{peb}{PEB}{positioning error bound}
\newacronym{per}{PER}{packet error rate}
\newacronym{pet}{PET}{privacy enhancing technology}
\newacronym{pg}{PG}{path gain}
\newacronym{pgd}{PGD}{proximal gradient descent}
\newacronym{phy}{PHY}{physical}
\newacronym{pki}{PKI}{public key infrastucture}
\newacronym{pl}{PL}{path loss}
\newacronym{pla}{PLA}{physically large array}
\newacronym{pll}{PLL}{phase-locked loop}
\newacronym{pmf}{PMF}{polymer microwave fiber}
\newacronym{pmu}{PMU}{Power Management Unit}
\newacronym{pn}{PN}{pseudo-noise}
\newacronym{poe}{PoE}{power-over-Ethernet}
\newacronym{pps}{1PPS}{pulse per second}
\newacronym{pr}{PR}{phase reversal}
\newacronym{prb}{PRB}{Physical Resource Block}
\newacronym{prbs}{PRBs}{Physical Resource Blocks}
\newacronym{prs}{PRS}{Peripheral Reflex System}
\newacronym{ps}{PS}{Processing System}
\newacronym{psd}{PSD}{power spectral density}
\newacronym{pse}{PSE}{power sourcing equipment}
\newacronym{psk}{PSK}{phase shift keying}
\newacronym{psm}{PSM}{power saving mode}
\newacronym{pss}{PSS}{primary synchronisation signal}
\newacronym{ptp}{PTP}{precision-time protocol}
\newacronym{ptrs}{PTRS}{Phase-Tracking Reference Signals}
\newacronym{ptw}{PTW}{paging time window}
\newacronym{pv}{PV}{photovoltaic}
\newacronym{pw}{PW}{planar wavefront}
\newacronym{pwm}{PWM}{pulse width modulation}
\newacronym{qam}{QAM}{quadrature amplitude modulation}
\newacronym{qos}{QoS}{quality-of-service}
\newacronym{qpsk}{QPSK}{quadrature phase-shift keying}
\newacronym{qrrls}{QR-RLS}{QR decomposition based recursive least squares}
\newacronym{quadriga}{QuaDRiGa}{QUAsi Deterministic RadIo channel GenerAtor}
\newacronym{ra}{RA}{Random Access}
\newacronym{ram}{RAM}{random-access memory}
\newacronym{ran}{RAN}{radio access network}
\newacronym{rar}{RAR}{Random Access Response}
\newacronym{rat}{RAT}{radio access technology}
\newacronym{rb}{Rb}{Rubidium}
\newacronym{rbs}{RBS}{radio base station}
\newacronym{rbw}{RBW}{resolution bandwidth}
\newacronym{rcs}{RCS}{radar cross section}
\newacronym{rdl}{RDL}{redistribution layer}
\newacronym{re}{RE}{radio element}
\newacronym{relu}{ReLU}{rectified linear unit}
\newacronym{rf}{RF}{radio frequency}
\newacronym{rfeh}{RFEH}{radio frequency energy harvesting}
\newacronym{rfic}{RFIC}{radio-frequency integrated circuit}
\newacronym{rfid}{RFID}{radio frequency identification}
\newacronym{rfpt}{RFPT}{radio frequency power transfer}
\newacronym{rfsoc}{RFSoC}{Radio Frequency System-on-Chip}
\newacronym{rir}{RIR}{room impulse response}
\newacronym{ris}{RIS}{reflective intelligent surface}%
\newacronym{rllmtc}{RLLMTC}{reliable low latency machine type communication}
\newacronym{rls}{RLS}{recursive least squares}
\newacronym{rms}{RMS}{root-mean-square}
\newacronym{rmse}{RMSE}{root-mean-square error}
\newacronym{rmt}{RMT}{random matrix theory}
\newacronym{rof}{RoF}{radio-over-fiber}
\newacronym{ros}{ROS}{robot operating system}
\newacronym{rpi}{RPi}{Raspberry Pi}
\newacronym{rrc}{RRC}{Radio Resource Connection}
\newacronym{rreq}{RREQ}{route request packet}
\newacronym{rsrp}{RSRP}{Reference Signals Received Power}
\newacronym{rsrq}{RSRQ}{Reference Signal Received Quality}
\newacronym{rss}{RSS}{received signal strength}
\newacronym{rssi}{RSSI}{received signal strength indicator}
\newacronym{rtc}{RTC}{real time clock}
\newacronym{rtf}{RTF}{reader talks first}
\newacronym{rtk}{RTK}{real time kinematics}
\newacronym{rts}{RTS}{ray tracing simulator}
\newacronym{ru}{RU}{Radio Unit}
\newacronym{rv}{RV}{random variable}
\newacronym{rw}{RW}{RadioWeaves}
\newacronym{rx}{RX}{receiver}
\newacronym{rzf}{RZF}{regularized zero forcing}
\newacronym{s-parameter}{S-parameter}{scattering parameter}
\newacronym{sa}{SA}{synchronization anchor}
\newacronym{sa5}{SA}{Stand Alone}
\newacronym{sar}{SAR}{specific absorption rate}
\newacronym{sbl}{SBL}{sparse Bayesian learning}
\newacronym{sbc}{SBC}{single-board computer}
\newacronym{scfdma}{SCFDMA}{single-carrier frequency division multiple access}
\newacronym{sdg}{SDG}{Sustainable Development Goal}
\newacronym{sdm}{SDM}{sigma-delta modulator}
\newacronym{sdma}{SDMA}{spatial-division multiple access}
\newacronym{sdn}{SDN}{software-defined network}
\newacronym{sdof}{SDoF}{sigma-delta over fiber}
\newacronym{sdr}{SDR}{software-defined radio}
\newacronym{se}{SE}{spectral efficiency}
\newacronym{sei}{SEI}{specific emitter identification}
\newacronym{sepic}{SEPIC}{single-ended primary-inductor converter}
\newacronym{ser}{SER}{symbol-error rate}
\newacronym{sf}{SF}{spreading factor}
\newacronym{sfn}{SFN}{single frequency network}
\newacronym{sfp}{SFP}{small form-factor pluggable}
\newacronym{sha}{SHA}{Secure Hash Algorithm}
\newacronym{sota}{SOTA}{State Of The Art}
\newacronym{stft}{STFT}{Short-Time Fourier Transform}
\newacronym{SigMF}{SigMF}{Signal Metadata Format}
\newacronym{simo}{SIMO}{single-input multiple-output}
\newacronym{sinr}{SINR}{signal-to-interference-plus-noise ratio}
\newacronym{siso}{SISO}{single-input single-output}
\newacronym{slam}{SLAM}{simultaneous localization and mapping}
\newacronym{slc}{SLC}{spatial leakage suppression}
\newacronym{slerp}{SLERP}{spherical linear interpolation}
\newacronym{sma}{SMA}{SubMiniature version A}
\newacronym{smc}{SMC}{specular multipath component}
\newacronym{smps}{SMPS}{switched mode power supply}
\newacronym{sndr}{SNDR}{signal-to-noise-and-distortion ratio}
\newacronym{snidr}{SNIDR}{signal-to-noise-and-interference-and-distortion ratio}
\newacronym{snir}{SNIR}{signal-to-interference-plus-noise ratio}
\newacronym{snr}{SNR}{signal-to-noise ratio}
\newacronym{soc}{SoC}{state of charge}
\newacronym{ss}{S-S}{Series-Series}
\newacronym{sp}{S-P}{Series-Parallel}
\newacronym{SoC}{SOC}{System on Chip}
\newacronym{spdt}{SPDT}{single pole double throw}
\newacronym{spi}{SPI}{Serial Peripheral Interface}
\newacronym{spst}{SPST}{single pole single throw}
\newacronym{sram}{SRAM}{static random-access memory}
\newacronym{srd}{SRD}{short-range device}
\newacronym{srls}{SRLS}{standard recursive least squares}
\newacronym{srs}{SRS}{Sounding Reference Signal}
\newacronym{ssb}{SSB}{synchronisation signal block}
\newacronym{ssd}{SSD}{solid state drive}
\newacronym{ssq}{SSQ}{simulator sickness questionnaire}
\newacronym{steam}{STEAM}{science, technology, engineering, the arts, and mathematics}
\newacronym{svd}{SVD}{singular value decomposition}
\newacronym{sw}{SW}{spherical wavefront}
\newacronym{swipt}{SWIPT}{simultaneous wireless information and power transfer}
\newacronym{synce}{SyncE}{Synchronous Ethernet}
\newacronym{ta}{TA}{timing advance}
\newacronym{tau}{TAU}{tracking area update}
\newacronym{tcer}{TCER}{transported to consumed energy ratio}
\newacronym{tcp}{TCP}{Transmission Control Protocol}
\newacronym{tcxo}{TCXO}{temperature compensated crystal oscillator}
\newacronym{tdd}{TDD}{time division duplexing}
\newacronym{tdma}{TDMA}{time division-multiple access}
\newacronym{tdoa}{TDOA}{time-difference-of-arrival}
\newacronym{tflm}{TFLM}{TensorFlow Lite for Microcontrollers}
\newacronym{thz}{THz}{Terahertz}
\newacronym{tinyml}{TinyML}{tiny machine learning}
\newacronym{to}{TO}{timing offset}
\newacronym{toa}{TOA}{time-of-arrival}
\newacronym{tof}{ToF}{time-of-flight}
\newacronym{tosm}{TOSM}{through-open-short-match}
\newacronym{tpms}{TPMS}{Tire-Pressure Monitoring System}
\newacronym{trl}{TRL}{technology readyness level}
\newacronym{trp}{TRP}{Transmission Reception Point}
\newacronym{tsn}{TSN}{time-sensitive networking}
\newacronym{ttf}{TTF}{tag talks first}
\newacronym{ttff}{TTFF}{Time To First Fix}
\newacronym{ttm}{TTM}{time to market}
\newacronym{ttn}{TTN}{The Things Network}
\newacronym{tx}{TX}{transmitter}
\newacronym{uart}{UART}{Universal Asynchronous Receiver/Transmitter}
\newacronym{uav}{UAV}{unmanned aerial vehicle}
\newacronym{uc}{UC}{use case}
\newacronym{ucie}{UCIe}{Universal Chiplet Interconnect Express}
\newacronym{udp}{UDP}{User Datagram Protocol}
\newacronym{ue}{UE}{user equipment}
\newacronym{ugv}{UGV}{unmanned ground vehicle}
\newacronym{uhd}{UHD}{USRP hardware driver}
\newacronym{uhf}{UHF}{ultra-high frequency}
\newacronym{ul}{UL}{uplink}
\newacronym{ula}{ULA}{uniform linear array}
\newacronym{uMIMO}{$\mu$-MIMO}{ultra-massive Multiple-Input Multiple-Output}
\newacronym{ummtc}{umMTC}{ultra massive machine type communication}
\newacronym{un}{UN}{United Nations}
\newacronym{upa}{UPA}{uniform planar array}
\newacronym{ura}{URA}{uniform rectangular array}
\newacronym{urllc}{URLLC}{ultra-reliable low-latency communications}
\newacronym{usrp}{USRP}{universal software radio peripheral}
\newacronym{uv}{UV}{unmanned vehicle}
\newacronym{uwb}{UWB}{ultrawideband}
\newacronym{v2v}{V2V}{vehicle-to-vehicle}
\newacronym{vco}{VCO}{voltage-controlled oscillator}
\newacronym{vep}{VEP}{virtual edge platform}
\newacronym{vlc}{VLC}{visible light communication}
\newacronym{vlp}{VLP}{visible light positioning}
\newacronym{vna}{VNA}{vector network analyzer}
\newacronym{voc}{VOC}{Voltatile Organic Compound}
\newacronym{votable}{VOTable}{Virtual Observatory Table}
\newacronym{vr}{VR}{virtual reality}
\newacronym{wb}{WB}{wideband}
\newacronym{wban}{WBAN}{wireless body area network}
\newacronym{wd}{WD}{Wireless distance}
\newacronym{wimax}{WiMAX}{Worldwide Interoperability for Microwave Access}
\newacronym{wlan}{WLAN}{wireless LAN}
\newacronym{wpt}{WPT}{wireless power transfer}
\newacronym{wr}{WR}{White Rabbit}
\newacronym{wrsn}{WRSN}{wireless rechargeable sensor network}
\newacronym{wsn}{WSN}{wireless sensor network}
\newacronym{xets}{XETS}{cross exponentially tapered slot}
\newacronym{xlmimo}{XL-MIMO}{extremely large-scale MIMO}
\newacronym{xr}{XR}{extended reality}
\newacronym{z3ro}{Z3RO}{zero third-order distortion}
\newacronym{zf}{ZF}{zero-forcing}
\newacronym{zmcscg}{ZMCSCG}{zero mean circularly symmetric complex Gaussian}
\newacronym{zmq}{ZMQ}{ZeroMQ}
\newacronym{fcf}{FCF}{frequency correlation function}
\makeglossaries

\input{template/auto_names}

\begin{document}

\defineauthors[false]{bert, lieven, liesbet, done, jona}

\title{A Solar-Powered TinyML Node for Multi-Species Bird Call Classification over LoRaWAN}

\author{
    \IEEEauthorblockN{Bert Pyck, Jona Cappelle, Lieven De Strycker, Liesbet Van der Perre}
    \IEEEauthorblockA{\textit{KU Leuven, ESAT-WaveCore}\\
    \textit{Ghent Technology Campus}, Ghent, Belgium \\
    bert.pyck@kuleuven.be}
}

\maketitle

\begin{abstract}

Bird populations are a key indicator of environmental health, yet they are usually monitored with smartphones or autonomous recorders whose audio is analysed only days or weeks later. This approach delays insight, produces large volumes of data and can capture human speech, which raises privacy concerns. Low-power wide-area networks could report detections in near real time, but their limited throughput rules out sending audio. This paper therefore presents a solar-powered acoustic sensor node that classifies bird vocalisations on an ESP32-S3 microcontroller and transmits only a \SI{2}{\byte} result over LoRaWAN, so that no audio is stored or sent. A \SI{74.8}{\kilo\byte} INT8 depthwise-separable convolutional neural network with a per-channel energy normalisation (PCEN) mel front-end that mirrors the training pipeline distinguishes 18 common species and a noise class. On a recording-level test split, it classifies \SI{89.3}{\percent} of \SI{3}{\second} frames and \SI{96.1}{\percent} of the bird recordings correctly. A measured detection cycle costs \SI{0.60}{\joule}, dominated by the recording rather than the classification. With a wake-on-sound trigger, the node would use about \SI{495}{\joule} per day at 500 detections, and a \SI{1.2}{\watt} solar panel supplies twice that on average even in a dark December, which keeps the node energy-neutral year-round.
\end{abstract}


\glsresetall

\section{Introduction}\label{sec:introduction}
Birds regulate insect pests, disperse seeds and recycle nutrients~\cite{gaston2018caseofbirds}, and as their populations respond quickly to land-use and climate change, they are widely used as indicators of environmental health. Across the European Union, the population index of 168 common bird species declined by \SI{17}{\percent} between 1990 and 2024, and by \SI{41}{\percent} for farmland birds~\cite{EEA2026CommonBirdIndex}. These trends rely largely on volunteer surveys, which are labour-intensive, limited in spatial and temporal coverage, and observer-dependent.

\Gls{pam} complements these surveys by recording continuously and non-invasively. Classifiers such as BirdNET~\cite{Kahl2021birdNET} identify thousands of species, but require smartphones, \glspl{sbc} or servers, so autonomous recorders such as the AudioMoth~\cite{hill2019audioMoth} and the Song Meter series~\cite{songmeter} store audio for weeks, to be analysed only after a site visit. This delays insight, produces large volumes of data and captures human speech, which raises privacy concerns~\cite{cretois2022privacy,sandbrook2021principles}. Near-real-time monitoring requires a node that reports wirelessly. \Gls{lorawan} is preferred over cellular technologies such as \gls{nbiot} because of its lower power consumption and cost, and its coverage in remote locations. However, like other \glspl{lpwan}, \gls{lorawan} achieves long range at low energy cost by limiting throughput and duty cycle~\cite{adelantado2017limits}, so raw audio cannot be transmitted. Interpreting the audio on the node and transmitting only compact results also costs less energy than sending raw sensor data~\cite{karic2025sendless, callebaut2021art}, and recordings, including any speech, are never stored or transmitted.
 
Such on-device inference falls within \gls{tinyml}, which brings machine learning to \glspl{mcu}. Bird call detection and classification on \glspl{mcu} have already been demonstrated~\cite{disabato2021birdsong,huang2024tinychirp,duboisset2026polychirp}, this work focuses on implementing the model and making the node energy-efficient, rather than on building a complete field-ready system with a dashboard. The aim is a coherent design in which the model fits in limited memory and the whole node runs on a small energy budget.

\begin{figure}[!t]
    \centering
    \resizebox{\columnwidth}{!}{%
        \includegraphics[origin=c, angle=180, height=5cm]{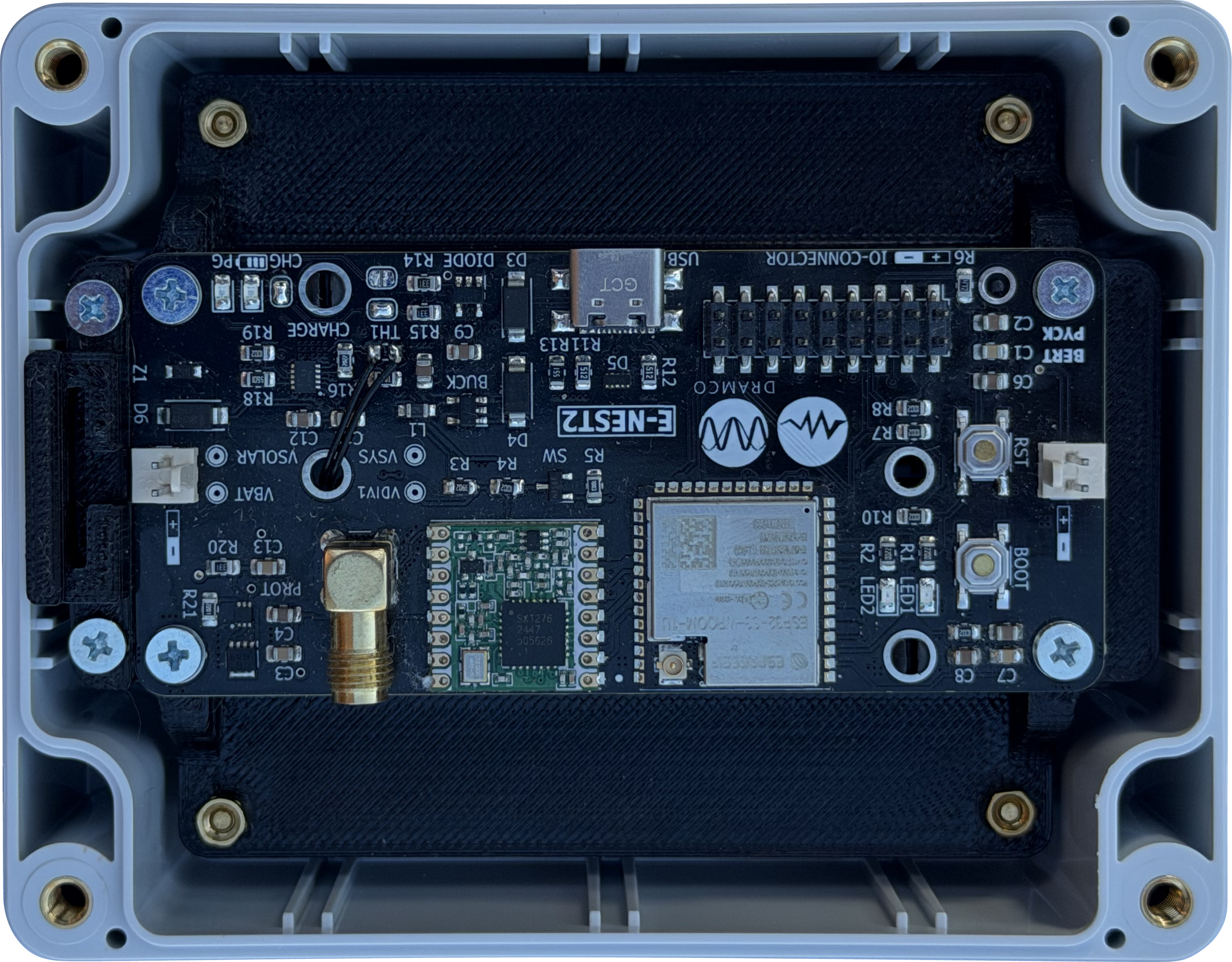}%
        \hspace{10mm}%
        \includegraphics[height=5cm]{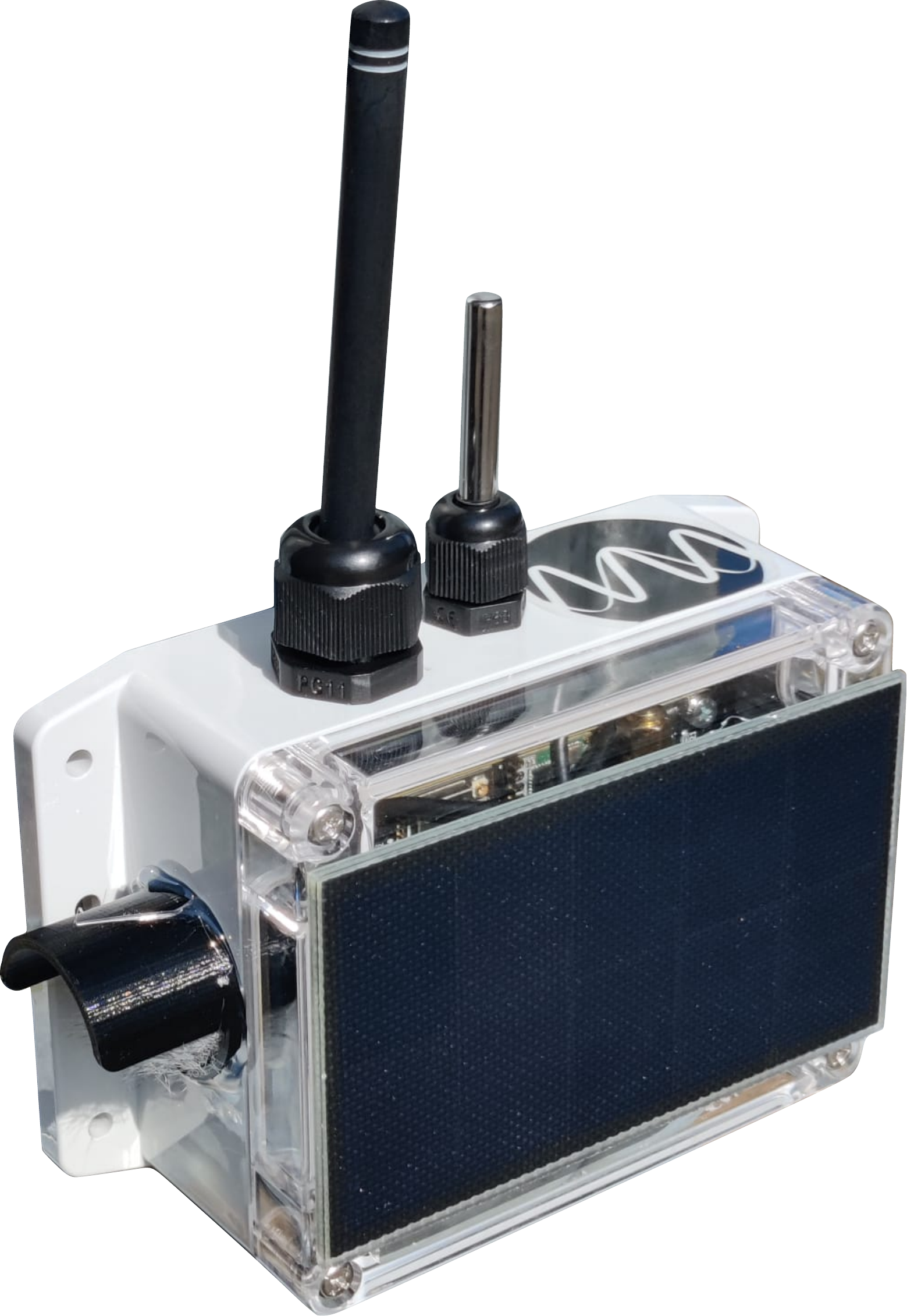}%
    }
    \caption{The prototype node, which records bird calls, classifies them on-device and transmits only the result over \gls{lorawan}. Left: the \gls{pcb} without external hardware. Right: a node deployed in the field.}
    \label{fig:birdnest_outdoor}
\end{figure}

\begin{figure*}[!t]
    \centering
    \includegraphics[width=\textwidth]{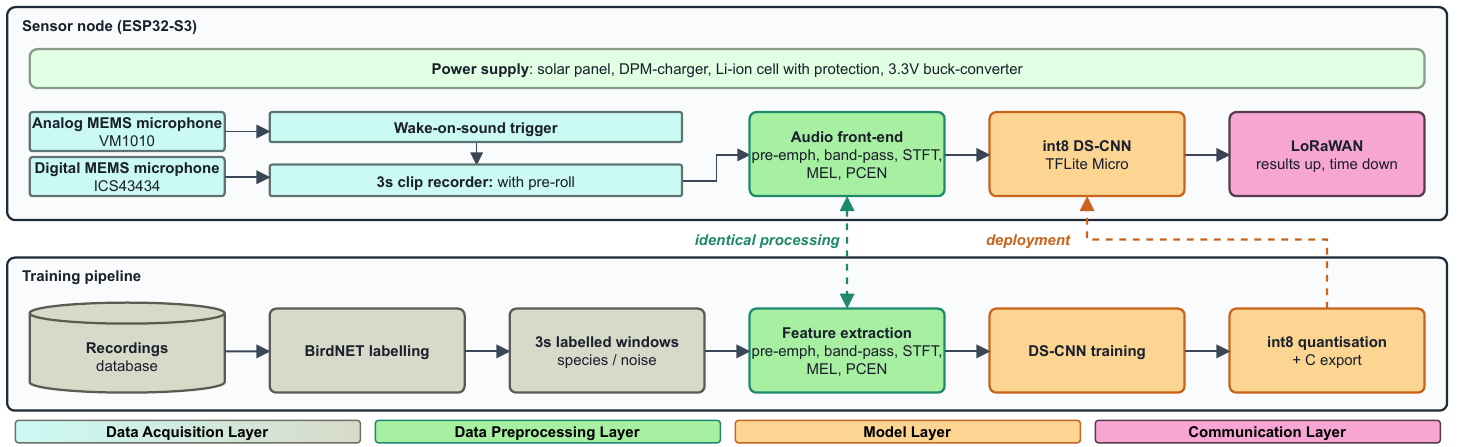}
    \caption{Block diagram of the low-power sensor node and the \gls{tinyml} training pipeline. The colours mark the four layers.}
    \label{fig:blockdiagram}
\end{figure*}

This paper presents a solar-charged \gls{lorawan} node that classifies bird vocalisations entirely on-device, and characterises it as a complete system. The main contributions are:
\begin{itemize}
  \item \textit{A complete, solar-powered node design} built around an ESP32-S3 and designed for wake-on-sound triggering and \gls{lorawan} transmission of \SI{2}{\byte} results, so that audio is never stored or transmitted.
  \item \textit{A multi-species classification model}: a \SI{74.8}{\kilo\byte} INT8 \gls{cnn} that classifies 18 species and a noise class on the \gls{mcu}, evaluated on a recording-level split.
  \item \textit{A per-stage energy analysis measured on the node}, combined with the calculated sleep energy into a daily solar energy balance and battery autonomy.
\end{itemize}

Section~\ref{sec:related_work} reviews related work and Section~\ref{sec:design_requirements} defines the requirements. Sections~\ref{sec:system_design}--\ref{sec:results} present the design, experimental setup and results, and Sections~\ref{sec:discussion_limitations} and~\ref{sec:conclusion_future} discuss and conclude.

\section{Related Work}\label{sec:related_work}

\subsection{Edge Bioacoustic Monitoring Systems}\label{sec:rw_systems}
Vuilliomenet et al.~\cite{vuilliomenet2026edgeai} grouped 82 studies on edge computing for biodiversity monitoring into four architectural types. Types~III and~IV classify on a gateway or server, e.g.\ a Jetson Nano receiving audio over Wi-Fi~\cite{hoechst2022birdedge}. Type~II (edge AI) systems run multi-species \glspl{cnn} such as BirdNET on \glspl{sbc}~\cite{vuilliomenet2025acoupi}, but draw up to several watts, which limits battery operation~\cite{vuilliomenet2026edgeai}. Type~I (TinyML) systems run quantised models on \glspl{mcu} and report over \glspl{lpwan}, but mostly detect one distinctive signal, such as chainsaws, mosquito wingbeats or a honeybee queen~\cite{andreadis2021illegal,kimutai2023mosquito,desimone2024queenbee}. Bird work on \glspl{mcu} follows this pattern, detecting any bird~\cite{disabato2021birdsong}, a single species~\cite{huang2024tinychirp} or five owl call types~\cite{lawrence2025tinyowl}, often gated by an acoustic threshold~\cite{prince2019detection,huang2024tinychirp}, and multi-species classification on an \gls{mcu} was demonstrated only recently~\cite{duboisset2026polychirp}. Our node keeps the Type~I hardware envelope but performs the multi-species classification of Type~II.

\subsection{On-Device Audio Processing and Models}\label{sec:rw_models}
These works share a common pipeline. A fixed-length clip, typically \SI{3}{\second}~\cite{huang2024tinychirp,lawrence2025tinyowl,duboisset2026polychirp}, is converted with the \gls{stft} into a mel spectrogram, which is log-compressed~\cite{huang2024tinychirp,lawrence2025tinyowl,duboisset2026polychirp}, reduced to \gls{mfcc}~\cite{schulthess2023tinybird} or normalised with \gls{pcen}~\cite{lostanlen2019pcen}. A compact network of a few convolutional and fully connected layers, trained in floating point and quantised to INT8, classifies the result on the \gls{mcu}~\cite{huang2024tinychirp,lawrence2025tinyowl,schulthess2023tinybird}. These networks are custom-built because standard architectures such as SqueezeNet~\cite{huang2024tinychirp} and MobileNetV2~\cite{lawrence2025tinyowl} exceeded the available \gls{mcu} RAM during inference: TinyOwlNet, for example, has three convolutional layers of 8, 16 and 32 filters (\SI{11}{\kilo\byte})~\cite{lawrence2025tinyowl}, and TinyChirp's mel \gls{cnn} has 25.6k parameters~\cite{huang2024tinychirp}.

Several of these works measure the energy of model processing or of individual stages~\cite{disabato2021birdsong,huang2024tinychirp,duboisset2026polychirp,schulthess2023tinybird}, but, to the best of our knowledge, none combines on-device multi-species classification with energy harvesting and a long-range radio link in one measured energy budget, the gap this paper addresses.

\section{Design Requirements}\label{sec:design_requirements}
The node is intended for unattended, year-round deployment at urban and semi-natural sites without mains power, so that seasonal activity, such as the breeding season, can be followed in near real time. For a design load of several hundred detections a day, this leads to four requirements:
\begin{description}[leftmargin=0pt, itemsep=1pt, font=\normalfont\itshape]
  \item[R1 -- Sensing:] capture vocalisations up to \SI{7600}{\hertz} during the daytime hours of vocal activity, which peaks around dawn~\cite{gil2020dawnchorus}, and run the energy-intensive preprocessing and model stages only when a candidate call is present.
  \item[R2 -- Classification:] classify 18 common local species, including acoustically similar ones, and a noise class. The model, the \SI{3}{\second} audio buffer and the front-end must fit in the \gls{mcu} memory, and the on-node features must match those used in training.
  \item[R3 -- Reporting:] only compact results may leave the node, within the \SI{1}{\percent} duty cycle of the EU868 band~\cite{adelantado2017limits} and The Things Network's fair-use limit of \SI{30}{\second} uplink airtime per day~\cite{ttn_fairuse}, no audio may be stored or transmitted~\cite{cretois2022privacy}.
  \item[R4 -- Energy:] at the design load, the daily energy consumption must not exceed the solar harvest, and the battery must bridge seven days without sun.
\end{description}
Section~\ref{sec:system_design} describes how each building block meets these requirements, and Section~\ref{sec:dl_requirements} evaluates them against the results.

\section{System Design}\label{sec:system_design}

\subsection{Overview and Hardware Platform}\label{sec:sd_overview}
Fig.~\ref{fig:blockdiagram} shows the sensor node and the \gls{tinyml} training pipeline. The node is organised into four layers: the Data Acquisition, Data Preprocessing, Model and Communication Layers. Only the Data Acquisition Layer differs between the two pipelines: the training pipeline takes archive recordings, whereas the node records with its own microphone. The other layers are mirrored, so that the audio is processed identically during training and on the node. The node is event-driven: it sleeps most of the time and only records, classifies and transmits when a candidate call is detected.

The node (Fig.~\ref{fig:birdnest_outdoor}) combines an ESP32-S3 \gls{mcu}, an RFM95 LoRa transceiver, a microphone and a solar-charged battery. The ESP32-S3 was chosen over more energy-efficient ultra-low-power \glspl{mcu}, such as the nRF52 or STM32L4, as a safe option with generous memory and speed: its \SI{8}{\mega\byte} PSRAM holds the tensor arena, the \SI{3}{\second} audio buffer and the features, with headroom for larger models, and its deep-sleep current is only \SI{8}{\micro\ampere}~\cite{esp32s3_datasheet}.

\subsection{Data Acquisition Layer}\label{sec:sd_acquisition}

To meet requirement R1, the first prototype used a digital \gls{mems} microphone (TDK InvenSense ICS-43434) that streams audio continuously over \gls{i2s}. A software trigger monitors the audio level and, when it exceeds a dynamic threshold, captures a \SI{3}{\second} frame for classification. Such a sound is a candidate call: loud enough to be a possible vocalisation, but not yet confirmed by the model. Because the ESP32-S3 and the ICS-43434 must stay active to monitor the level, this node draws about \SI{46}{\milli\ampere} during the daily listening window from 06:00 to 21:00. In the target design, a wake-on-sound \gls{mems} microphone, the Vesper VM1010, removes this cost. It listens at \SI{10}{\micro\ampere} while the \gls{mcu} is in deep sleep~\cite{vm1010_datasheet}, and wakes the ESP32-S3 when the sound level exceeds a threshold set with external resistors. This threshold trades missed calls against false wake-ups. The model classifies false wake-ups as noise, at the energy cost of one detection cycle each. The energy budget (Sections~\ref{sec:res_sleep} and~\ref{sec:res_balance}) assumes this VM1010 trigger.

\subsection{Data Preprocessing Layer}\label{sec:sd_features}
Both pipelines apply the same chain to each \SI{3}{\second} frame, after archive recordings are converted to mono and resampled to \SI{16}{\kilo\hertz}. The audio is pre-emphasised (coefficient 0.97) and band-pass filtered with a sixth-order Butterworth filter from \SIrange{200}{7600}{\hertz}, which removes wind and traffic rumble and stays below the Nyquist frequency. An \gls{stft} ($N_\text{FFT}=512$, hop of 160 samples) is projected onto 64 mel bands over the same range, and \gls{pcen}~\cite{lostanlen2019pcen} ($\tau=\SI{0.4}{\second}$, $\alpha=0.98$, $\delta=2$, $r=0.5$) replaces the logarithm. \gls{pcen} suppresses stationary background noise and makes the features largely independent of the microphone gain, which reduces the mismatch between the archive recordings and the node's microphone. On the node, the resulting $64\times297$ spectrogram is computed by a C implementation of the Python reference, with all constants exported from the training pipeline, so that both compute identical features.%

\subsection{Model Layer}\label{sec:sd_model}
\begin{figure}[!h]
    \centering
    \includegraphics[width=1\columnwidth]{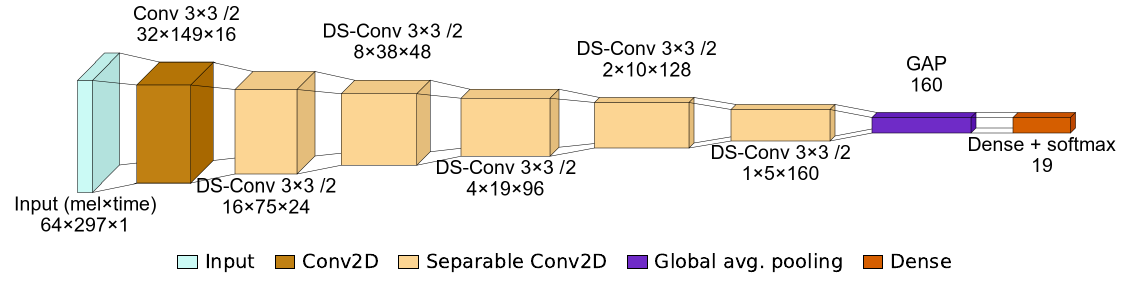}
    \caption{Architecture of the DS-CNN classifier.}
    \label{fig:dscnn}
\end{figure}

The node classifies each spectrogram with a \gls{dscnn}~\cite{zhang2018helloedgekeywordspotting} (Fig.~\ref{fig:dscnn}). A $3\times3$ convolution with 16 channels is followed by five depthwise-separable $3\times3$ convolutions with 24, 48, 96, 128 and 160 channels, all with stride 2, batch normalisation and ReLU. Global average pooling, dropout and a softmax layer over the 18 species and the noise class complete the network, which has \num{46.8}k parameters in total. After training, the model is fully quantised to INT8 with post-training quantisation into a \SI{74.8}{\kilo\byte} model that runs with \gls{tflm}. A detection is transmitted only when the top class is a species with a confidence of at least \SI{70}{\percent}. Of the three trained widths, this one gave the best trade-off between accuracy and resource use (Section~\ref{sec:res_classification}).

\subsection{Communication Layer}\label{sec:sd_lorawan}
Results are sent over \gls{lorawan} as a Class~A device on EU868, activated over the air, with an RFM95 transceiver that draws at most \SI{1}{\micro\ampere} in sleep~\cite{sx1276_datasheet}. Each detection is encoded in a \SI{2}{\byte} payload, one byte for the class index and one for the confidence, as \gls{lorawan} already provides node identity, ordering and integrity through the DevAddr, the frame counter and the MIC. With \gls{adr} enabled, the node starts at SF7/\SI{125}{\kilo\hertz}, where an uplink takes \SI{46}{\milli\second} of airtime, so the fair-use limit of \SI{30}{\second} per day allows about 650 uplinks per day, while the \SI{1}{\percent} duty cycle, one uplink every \SI{4.6}{\second}, is not limiting. Uplinks are unconfirmed, so that, apart from \gls{adr} commands, the only downlink is the network time: a DeviceTimeReq MAC command is added to an uplink, and the network server returns the time in that uplink's receive window. As this request is only sent when the clock is unset, older than \SI{24}{\hour} or restored after a deep sleep, about one downlink per day is needed, well within the fair-use limit of ten~\cite{ttn_fairuse}.

\subsection{Power Management}\label{sec:sd_power}
The node is powered by two 2900 mAh Li-ion cells in parallel, recharged by a \SI{1.2}{\watt} solar panel through a BQ24210 solar charger and protected by a BQ2970 battery protector. The network time, converted to local time, limits listening to the daily listening window, within which the \gls{mcu} deep-sleeps while only the trigger microphone listens. Outside the daily listening window, it sleeps until the listening window opens or the next battery check is due. Below \SI{3.4}{\volt}, the node deep-sleeps and only resumes above \SI{3.7}{\volt}, a hysteresis voltage prevents it from dropping below the limit again as soon as the radio switches on. After 100 noise classifications within one hour, e.g.\ due to rain or wind, it also deep-sleeps for \SI{30}{\minute}. During a deep sleep, the clock is kept in RTC memory and corrected at the next uplink.

\section{Experimental Setup}\label{sec:experimental_setup}

\subsection{Dataset, Labelling and Training}\label{sec:es_dataset}
The target species are among the birds most commonly observed in the deployment area: blackbird, blue tit, carrion crow, chaffinch, common whitethroat, dunnock, goldfinch, great tit, greenfinch, house sparrow, jay, little owl, magpie, mallard, robin, rose-ringed parakeet, starling and wren. In total, 4955 Xeno-canto recordings~\cite{xenocanto} were cut into \SI{3}{\second} frames with a stride of \SI{1}{\second}. As archive labels apply to whole recordings, BirdNET~\cite{Kahl2021birdNET} verifies each frame: a frame receives the recording's species if BirdNET scores that species at least 0.8 and highest among the target species, becomes noise if all target species score below 0.1, and is discarded otherwise. Of the 3352 recordings with at least one confirmed frame, at most 50 bird and 10 noise frames are taken per recording, so that long recordings do not dominate, giving \num{51297} bird and \num{15503} noise frames, supplemented by \num{3360} noise frames from ESC-50~\cite{piczak2015esc50}. As frames from one recording share the individual bird and background, a frame-level split would overestimate the accuracy, so the recordings are split at recording level, stratified by species, into training, validation and test sets of 2252, 563 and 537 recordings.

All models are trained with Adam, a cosine-decaying learning rate starting at $10^{-3}$ and early stopping on the validation loss, using class-balanced weights with the noise class weighted three times, SpecAugment and random blending with noise frames. To select the model size, the \gls{dscnn} is also trained at half and double width, with everything else identical. Performance is reported per frame (accuracy and macro F1) and per recording, by averaging the softmax outputs over the frames of each test recording, and the INT8 accuracy is measured with the quantised TFLite model.

\subsection{Prototype and Measurement Setup}\label{sec:es_prototype}
As the VM1010 is not yet populated, the energy budget is calculated for the target design, in which the node deep-sleeps between cycles and at night. The firmware records at \SI{80}{\mega\hertz} and switches to \SI{240}{\mega\hertz} for feature extraction and model processing. The energy of one detection cycle, from wake-up to transmission, is measured with a Joulescope JS220. A test firmware wakes the node from deep sleep with a timer, instead  of the VM1010, runs one cycle and raises a separate GPIO pin during each stage, which the Joulescope records together with the current and voltage. The energy of a stage is the integral of the power while its pin is high. The transmission is a LoRa packet with the same \SI{15}{\byte} PHY payload as a \gls{lorawan} uplink at SF7, without the receive windows. The calculated sleep energy (Section~\ref{sec:res_sleep}) is combined with the measured cycle into the daily consumption (Section~\ref{sec:res_balance}), which is valid because the energy of a cycle does not depend on how long the node has slept.

\section{Results}\label{sec:results}

\subsection{Classification Performance}\label{sec:res_classification}

\begin{table}[!h]
    \centering    
    \resizebox{\columnwidth}{!}{%
    \begin{tabular}{lrrcccc}
        \toprule
         & & & \multicolumn{2}{c}{Frame (\%)} & Rec. (\%) & INT8 \\
        \cmidrule(lr){4-5}
        Model & Params & kB & Acc. & F1 & Acc. & Acc. (\%) \\
        \midrule
        DS-CNN $\times$0.5                 & 13.7k  & 32.7  & 85.1 & 86.1 & 87.3 & 85.2 \\
        \textbf{DS-CNN $\times$1 (used)}   & 46.8k  & 74.8  & \textbf{89.3} & \textbf{90.5} & \textbf{91.9} & \textbf{87.2} \\
        DS-CNN $\times$2                   & 171.4k & 216.1 & 91.1 & 92.2 & 93.0 & 90.8 \\
        \bottomrule
    \end{tabular}}
    \caption{Test results of the DS-CNN at three widths (18 species + noise). Frame = one \SI{3}{\second} window, F1 = macro F1, Rec.\ = outputs averaged per recording, with its bird and noise frames as separate groups (1287 groups), kB = INT8 model size, INT8 = frame accuracy of the INT8 model on \num{2000} random test frames. $\times$0.5 is the mean of two training runs.}
    \label{tab:model_comparison}
\end{table}

All models were evaluated on the same test set of 537 recordings and 337 ESC-50 clips (\num{11977} frames), none of which were used for training or model selection (Table~\ref{tab:model_comparison}). Halving the width costs 4 to 5 percentage points, whereas doubling it gains only 1 to 2 points at three times the size and computation, so the node uses width $\times$1.

This model classifies \SI{89.3}{\percent} of the test frames correctly and, with its outputs averaged per recording, assigns \SI{96.1}{\percent} of the bird recordings (516 of 537) to the correct species. The INT8 version deployed on the node reaches \SI{87.2}{\percent} on \num{2000} random test frames, 2.1 points below the floating-point model. Species are rarely confused with each other: about \SI{80}{\percent} of the errors involve the noise class, and a species predicted for a bird frame is correct in \SI{97.0}{\percent} of the cases. The main weakness is noise: \SI{21.2}{\percent} of the noise frames are classified as a bird, against \SI{3.6}{\percent} of the bird frames as noise. However, most noise frames come from parts of bird recordings in which BirdNET found no target species, so some may still contain faint calls. The \SI{70}{\percent} confidence threshold mainly removes errors, as correct frames have a mean confidence of 0.93 and wrong frames 0.67: of the outputs averaged per recording, \SI{78.2}{\percent} (1006 of 1287 groups) pass it, and \SI{96.7}{\percent} of these are correct.

On the node, the firmware occupies \SI{1.03}{\mega\byte} of flash, including the model, and all buffers use \SI{7}{\percent} of the \SI{8}{\mega\byte} PSRAM. Compiled on a PC, the C front-end yields the same predicted class as the Python features for all 450 test frames checked.

\subsection{Energy of a Detection Cycle}\label{sec:res_energy}

\begin{table}[!h]
    \centering
    \footnotesize    
    \setlength{\tabcolsep}{3pt}
    \begin{tabular*}{\columnwidth}{@{\extracolsep{\fill}}lrrrr@{}}
        \toprule
        Stage & Time (ms) & $P$ (mW) & $E$ (mJ) & Share (\%) \\
        \midrule
        Wake-up                     & 88.3   & 143.5 & 12.7  & 2.1  \\
        Recording                   & 3119.4 & 152.9 & 476.8 & 79.0 \\
        Feature extraction          & 216.2  & 271.4 & 58.7  & 9.7  \\
        Model processing            & 129.2  & 268.6 & 34.7  & 5.8  \\
        LoRa transmission           & 50.1   & 406.4 & 20.4  & 3.4  \\
        \midrule
        \textbf{Detection cycle}    & \textbf{3603.2} & \textbf{167.4} & \textbf{603.3} & \textbf{100} \\
        \quad of which edge AI      & 345.4  & 270.4 & 93.4  & 15.5 \\
        \bottomrule
    \end{tabular*}
    \caption{Measured duration, power and energy of one detection cycle at \SI{3.32}{\volt} and SF7.} %
    \label{tab:stage_energy}
\end{table}

\begin{figure}[!h]
    \centering
    \input{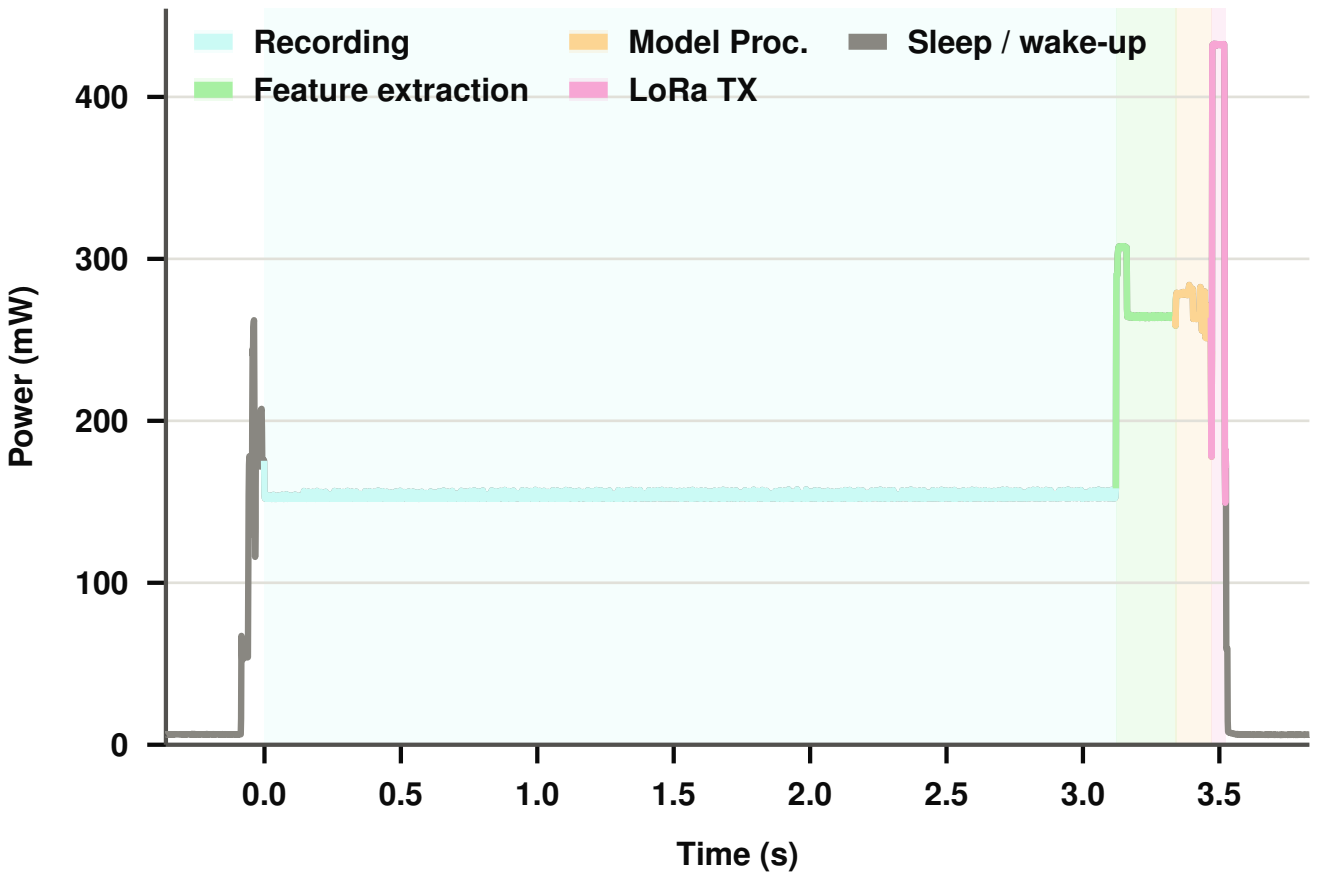}
    \caption{Power drawn from the battery during one detection cycle.}%
    \label{fig:current_trace}
\end{figure}

One detection cycle takes \SI{3.6}{\second} and \SI{0.60}{\joule} (Fig.~\ref{fig:current_trace}, Table~\ref{tab:stage_energy}). Recording dominates with \SI{79}{\percent}, as the \gls{mcu} stays awake while the \SI{3}{\second} frame arrives over \gls{i2s}. The stages with a higher power are short: feature extraction and model processing take only \SI{15.5}{\percent} of the energy, and the LoRa transmission at SF7 only \SI{3.4}{\percent}. The receive windows that \gls{lorawan} opens after each uplink were not measured. If the \gls{mcu} sleeps while waiting for them, they add about \SI{7}{\milli\joule}, or \SI{1}{\percent} of a cycle, which is neglected below.

\subsection{Sleep Energy}\label{sec:res_sleep}
Between detection cycles, the \gls{mcu} deep-sleeps and only the VM1010 listens, at \SI{10}{\micro\ampere}~\cite{vm1010_datasheet}. For the rest of the node, \SI{678}{\micro\ampere} is assumed. As the ESP32-S3 and the RFM95 draw only \SI{8}{\micro\ampere} and \SI{1}{\micro\ampere}~\cite{esp32s3_datasheet,sx1276_datasheet}, most of this current is drawn by the voltage regulator, the BQ24210 charger, the BQ2970 battery protector and leakage. The total of \SI{688}{\micro\ampere}, or \SI{2.28}{\milli\watt} at \SI{3.32}{\volt}, costs \SI{197}{\joule} per day, the energy of about 330 detection cycles. Listening with the \gls{mcu} instead, as the prototype now does, would cost \SI{8.3}{\kilo\joule} per day over the \SI{15}{\hour} listening window, more than the panel harvested on any day of December.

\subsection{Daily Energy Balance and Autonomy}\label{sec:res_balance}

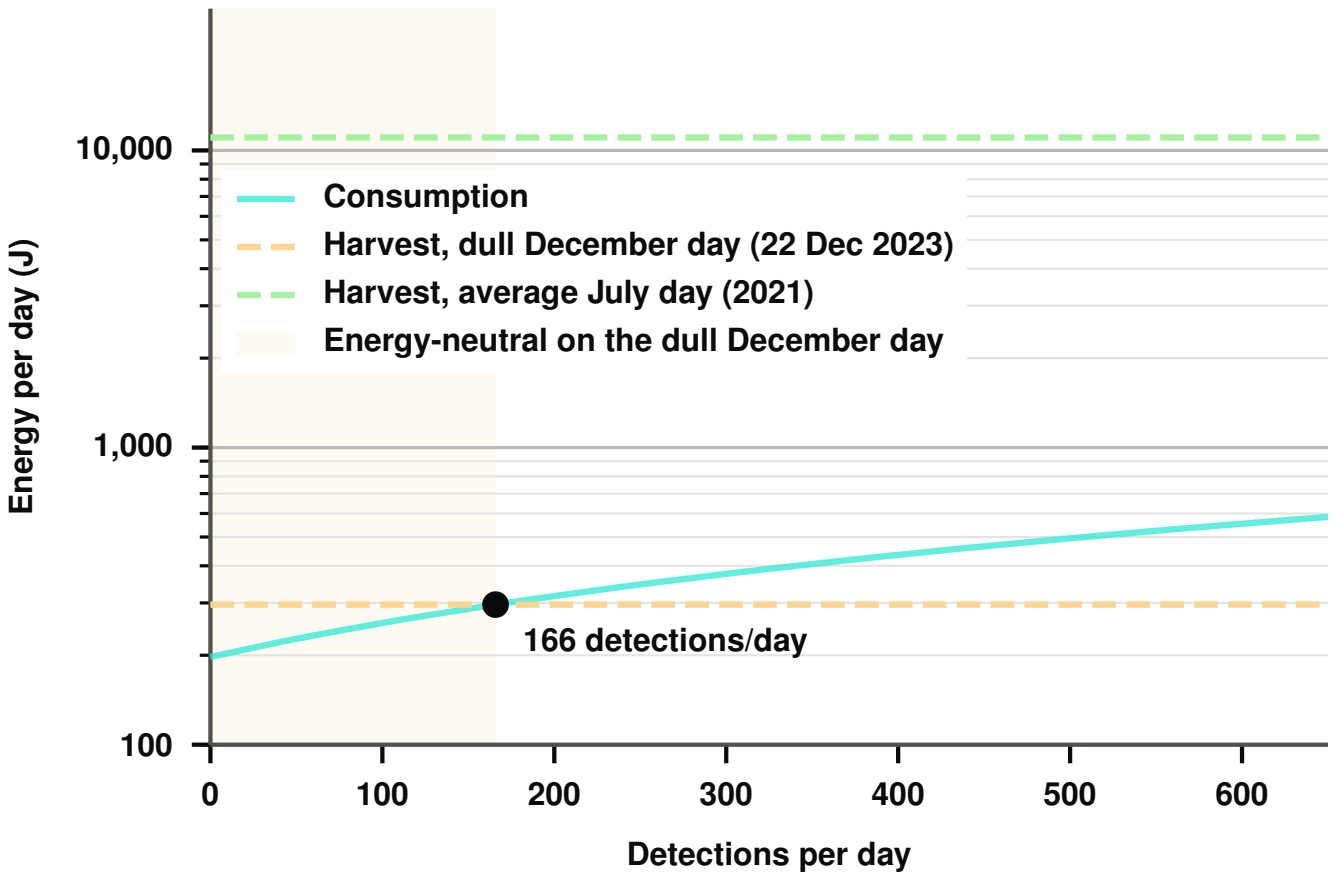
\begin{figure}[!h]
    \centering
    \begingroup
\providecommand\EBwidth{\linewidth}%
\providecommand\EBheight{2.3in}%
\providecommand\EBfont{\fontfamily{phv}\fontseries{b}\fontsize{6}{7.2}\selectfont}%
\definecolor{ebInk}{HTML}{0B0B0B}%
\definecolor{ebMuted}{HTML}{52514E}%
\definecolor{ebConsumption}{HTML}{30E8D5}%
\def\EBconsumptionOpacity{0.757}%
\definecolor{ebDark}{HTML}{FCD593}%
\definecolor{ebJuly}{HTML}{A7F0A2}%
\definecolor{ebGridMajor}{HTML}{B8B8B8}%
\definecolor{ebGridMinor}{HTML}{E4E4E4}%
\def\EBconsumptionLabel{Consumption}%
\def\EBdarkLabel{Harvest, dull December day (22 Dec 2023)}%
\def\EBjulyLabel{Harvest, average July day (2021)}%
\def\EBshadeLabel{Energy-neutral on the dull December day}%
\def\EBxlabel{Detections per day}%
\def\EBylabel{Energy per day (J)}%
\def\EBbreakEvenText{detections/day}%
\def\EBdark{296.1}%
\def\EBjuly{11057.2}%
\def\EBxmin{0}%
\def\EBxmax{650}%
\def\EBxticks{0,100,...,600}%
\def\EBymin{100}%
\def\EBymax{30000}%
\def\EBlinewidth{1.2bp}%
\tikzset{eb dashes/.style={dash pattern=on 4.44bp off 1.92bp}}%
\def\EBshadeOpacity{0.12}%
\pgfplotsset{
    eb line legend/.style={legend image code/.code={\EBfont\draw[##1, line cap=butt] (0bp,0bp) -- (10.8bp,0bp);}},
    eb patch legend/.style={legend image code/.code={\EBfont\path[##1] (0bp,-2.1bp) rectangle (10.8bp,2.1bp);}},
}%
\pgfplotstableread{
n    E
0    197.4
22   210.2
43   223.1
65   236.0
87   248.9
108  261.8
130  274.7
152  287.6
173  300.5
195  313.4
217  326.3
238  339.2
260  352.1
282  364.9
303  377.8
325  390.7
347  403.6
368  416.5
390  429.4
412  442.3
433  455.2
455  468.1
477  481.0
498  493.9
520  506.8
542  519.7
563  532.5
585  545.4
607  558.3
628  571.2
650  584.1
}\EBdata%
\pgfplotstablegetrowsof{\EBdata}%
\pgfmathtruncatemacro\EBlastseg{\pgfplotsretval-2}%
\def\EBneven{0}%
\pgfplotsforeachungrouped \EBi in {0,...,\EBlastseg}{%
  \pgfmathtruncatemacro\EBj{\EBi+1}%
  \pgfplotstablegetelem{\EBi}{n}\of\EBdata\let\EBna\pgfplotsretval
  \pgfplotstablegetelem{\EBi}{E}\of\EBdata\let\EBEa\pgfplotsretval
  \pgfplotstablegetelem{\EBj}{n}\of\EBdata\let\EBnb\pgfplotsretval
  \pgfplotstablegetelem{\EBj}{E}\of\EBdata\let\EBEb\pgfplotsretval
  \pgfmathparse{and(\EBdark>=\EBEa,\EBdark<=\EBEb)}%
  \ifdim\pgfmathresult pt>0.5pt\relax
    \pgfmathsetmacro\EBneven{\EBna+(\EBdark-\EBEa)/(\EBEb-\EBEa)*(\EBnb-\EBna)}%
  \fi
}%
{\pgfkeys{/pgf/fpu, /pgf/fpu/output format=fixed}%
 \pgfmathparse{ln(\EBjuly/\EBymin)/ln(\EBymax/\EBymin) - 0.03}%
 \xdef\EBlegendy{\pgfmathresult}}%
\def\EBlogtick{\pgfkeys{/pgf/fpu=true, /pgf/fpu/output format=fixed}\pgfmathparse{10^\tick}%
  \pgfmathprintnumber[fixed, precision=0, 1000 sep={,}, assume math mode=true]{\pgfmathresult}}%
\def\EBpicture#1#2{%
\begin{tikzpicture}
\begin{axis}[
    scale only axis, width=#1, height=#2,
    set layers,
    font=\EBfont,
    xmin=\EBxmin, xmax=\EBxmax, xtick/.expanded={\EBxticks},
    ymode=log, ymin=\EBymin, ymax=\EBymax, log basis y=10,
    xticklabel={\pgfmathprintnumber[assume math mode=true]{\tick}},
    yticklabel={\EBlogtick},
    xlabel={\EBxlabel}, ylabel={\EBylabel},
    separate axis lines,
    axis x line*=bottom, axis y line*=left,
    x axis line style={-}, y axis line style={-},
    axis line style={ebMuted, line width=0.8bp},
    tick align=outside, tick pos=left,
    major tick length=3.5bp, minor tick length=2bp,
    every tick/.style={ebInk, line width=0.8bp},
    minor tick style={ebInk, line width=0.6bp},
    tick label style={text=ebInk, font=\EBfont},
    label style={text=ebInk, font=\EBfont},
    ymajorgrids, yminorgrids,
    major grid style={ebGridMajor, line width=0.6bp},
    minor grid style={ebGridMinor, line width=0.4bp},
    legend cell align=left,
    legend style={
        at={(0,\EBlegendy)}, anchor=north west,
        xshift=1.8bp, yshift=-1.8bp,                     %
        fill=white, draw=none, overlay,                  %
        font=\EBfont, text=ebInk,
        inner xsep=2.4bp, inner ysep=2.4bp,              %
        nodes={inner sep=0pt, text height=4.5bp, text depth=1.5bp},
        row sep=3bp,                                     %
        /tikz/every odd column/.append style={column sep=4.8bp},   %
    },
    eb line legend,
]
\begin{pgfonlayer}{axis background}
  \fill[ebDark, fill opacity=\EBshadeOpacity]
      (axis cs:\EBxmin,\EBymin) rectangle (axis cs:\EBneven,\EBymax);
\end{pgfonlayer}
\addplot[ebConsumption, draw opacity=\EBconsumptionOpacity, line width=\EBlinewidth, no marks]
    table[x=n, y=E] {\EBdata};
\addlegendentry{\EBconsumptionLabel}
\addplot[ebDark, line width=\EBlinewidth, eb dashes, no marks]
    coordinates {(\EBxmin,\EBdark) (\EBxmax,\EBdark)};
\addlegendentry{\EBdarkLabel}
\addplot[ebJuly, line width=\EBlinewidth, eb dashes, no marks]
    coordinates {(\EBxmin,\EBjuly) (\EBxmax,\EBjuly)};
\addlegendentry{\EBjulyLabel}
\addlegendimage{draw=none, fill=ebDark, fill opacity=\EBshadeOpacity, eb patch legend}
\addlegendentry{\EBshadeLabel}
\fill[ebInk] (axis cs:\EBneven,\EBdark) circle[radius=2.5bp];%
\node[anchor=north west, inner sep=0pt, text=ebInk, font=\EBfont]
    at ([xshift=5bp, yshift=-4bp]axis cs:\EBneven,\EBdark)
    {\pgfmathprintnumber[fixed, precision=0, assume math mode=true]{\EBneven}~\EBbreakEvenText};
\end{axis}
\end{tikzpicture}}%
\edef\EBprobeW{\the\dimexpr\EBwidth-40pt\relax}%
\edef\EBprobeH{\the\dimexpr\EBheight-30pt\relax}%
\setbox0=\hbox{\EBpicture{\EBprobeW}{\EBprobeH}}%
\edef\EBaxW{\the\dimexpr\EBprobeW-\wd0+\EBwidth\relax}%
\edef\EBaxH{\the\dimexpr\EBprobeH-\ht0-\dp0+\EBheight\relax}%
\EBpicture{\EBaxW}{\EBaxH}%
\endgroup
    \caption{Daily energy consumption versus the number of detection cycles (logarithmic energy axis), compared with the solar harvest in Uccle on a dull December 2023 day (22~December, with only \SI{10}{\percent} of the month's days darker) and an average July 2021 day. The dots mark the cycles each day sustains, 166 and 650, the axis ends at the fair-use limit of 650 cycles at SF7.}
    \label{fig:energy_balance}
\end{figure}

For $N$ detection cycles per day, the daily consumption is
\begin{equation}
    E_\text{day} = N E_\text{cycle} + P_\text{sleep}\,(\SI{86400}{\second} - N t_\text{cycle}),
    \label{eq:eday}
\end{equation}
with $E_\text{cycle} = \SI{0.603}{\joule}$ and $t_\text{cycle} = \SI{3.60}{\second}$ from Table~\ref{tab:stage_energy} and $P_\text{sleep} = \SI{2.28}{\milli\watt}$. Every cycle is conservatively assumed to end in an uplink, although frames classified as noise or below the threshold are not transmitted, and $N$ is limited to 650, the fair-use limit at SF7.

The harvest of the \SI{1.2}{\watt} panel was calculated from the daily mean global irradiance measured by the Royal Meteorological Institute of Belgium in Uccle~\cite{kmi_aws_opendata}, converted into equivalent hours of full sun (\SI{1000}{\watt\per\square\metre}) for a horizontal panel, assuming that \SI{60}{\percent} of the panel's rated output reaches the battery. As the harvest varies strongly from day to day, every day of two exceptionally dull months was evaluated: the winter month December 2023, with \SI{31}{\percent} less irradiation than the 1991--2020 normal~\cite{kmi_report_202312}, and the summer month July 2021. Rather than on the single darkest day, the winter case is based on a dull December day, on which only \SI{10}{\percent} of the days of the month were darker, and the summer case on the average day of July 2021.

At the design load of 500 cycles per day, the node needs \SI{495}{\joule} per day, \SI{61}{\percent} of which goes to the detection cycles. The harvest ranges from \SI{128}{\joule} on the darkest day, 19~December 2023, to \SI{18.8}{\kilo\joule} on the sunniest, 2~July 2021. The dull December day of Fig.~\ref{fig:energy_balance} harvests \SI{296}{\joule} and sustains only 166 cycles, and on eight days of December 2023 the harvest fell below the consumption at the design load. %
The node, however, only needs to be energy-neutral over longer periods, as the battery bridges single dark days: averaged over December 2023, the harvest of \SI{974}{\joule} per day is 2.0 times the consumption and would sustain about 1300 cycles per day, twice the fair-use limit. In July 2021, the average day harvests \SI{11.1}{\kilo\joule}, 19 times the consumption at 650 cycles, and even the darkest day 1.8 times. As December is the darkest month, the node is energy-neutral throughout the year at the design load. Of the \SI{75}{\kilo\joule} that the two cells store, \SI{56}{\kilo\joule} is assumed usable above the \SI{3.4}{\volt} cut-off, enough for 114 days at the design load without any sun.

Feature extraction and model processing cost \SI{47}{\joule} per day at the design load, \SI{9.4}{\percent} of the consumption and \SI{4.8}{\percent} of the mean December harvest. If the model processing energy of the $\times$2 model scales with its 3.2 times as many operations, it adds \SI{77}{\milli\joule}, or \SI{13}{\percent}, per cycle, and the mean December harvest still covers the consumption 1.8 times. Multi-species classification thus fits well within the energy budget of a small solar panel: the recording, not the classification, determines how many detections the node can afford.

\section{Discussion}\label{sec:discussion_limitations}
\subsection{Requirements Revisited}\label{sec:dl_requirements}
At the design load of several hundred cycles per day, all four requirements of Section~\ref{sec:design_requirements} are met. R1: the node samples at \SI{16}{\kilo\hertz} and runs the energy-intensive stages only after a trigger. The wake-on-sound trigger is not yet part of the prototype, but it is essential, as listening with the \gls{mcu} would cost 17 times the daily consumption. R2: the INT8 model classifies 18 species and noise with \SI{87.2}{\percent} frame accuracy, all buffers use \SI{7}{\percent} of the PSRAM, and the C front-end matches the training pipeline. R3: only \SI{2}{\byte} results leave the node, up to about 650 uplinks per day at SF7. R4: the mean December harvest is two times the consumption, and the battery would last 114 days without sun, far more than the required seven.
 
\subsection{Limitations}\label{sec:dl_limitations}
The classifier was trained and tested on archive recordings labelled by BirdNET, so a field evaluation on the node's own recordings is still needed, in particular for the noise class, which causes most errors, for overlapping calls and for species outside the target set. The sleep current and the receive windows remain to be measured once the VM1010 is populated, and the budget assumes that the \gls{mcu} sleeps during the receive windows, which the firmware does not yet do. The harvest was estimated from the irradiance at a single station with an assumed efficiency and still has to be measured on the node, including the charger's behaviour at very low irradiance. With \SI{50}{\percent} instead of \SI{60}{\percent}, the mean December harvest would still cover the consumption 1.6 times.

\section{Conclusion and Future Work}\label{sec:conclusion_future}
This paper showed that classifying 18 bird species and noise on a microcontroller, with a \SI{74.8}{\kilo\byte} INT8 model and \SI{2}{\byte} \gls{lorawan} uplinks, fits within the energy budget of a small solar-powered node. A measured detection cycle costs \SI{0.60}{\joule}, of which feature extraction and inference take only \SI{15.5}{\percent}: the recording, not the classification, dominates. Including the calculated sleep energy of the wake-on-sound design, the node consumes \SI{495}{\joule} per day at 500 cycles, which a \SI{1.2}{\watt} panel covers twice over on average, even in a dark December, while the battery alone would last 114 days. Future work includes populating and measuring the wake-on-sound microphone, a field deployment, combining consecutive frames into one detection to raise the accuracy and reduce the number of uplinks, and porting the node to an ultra-low-power \gls{mcu}.

\section*{Acknowledgment}
This work was supported by the Smart Networks and Services Joint Undertaking (SNS JU) under the European Union's Horizon Europe research and innovation programme, grant agreement No.~101191936 (SUSTAIN-6G). The authors gratefully acknowledge the Xeno-canto contributors for sharing their recordings.
{\footnotesize \printbibliography}

\end{document}